\documentclass[prmaterials,twocolumn,superscriptaddress,showpacs,amsmath,amssymb,floatfix]{revtex4-2}

\usepackage{graphicx}
\usepackage{bm}
\usepackage{xcolor}
\usepackage[colorlinks=true,linkcolor=blue,citecolor=blue,urlcolor=blue]{hyperref}

\newcommand{\shc}{\sigma^{s}_{ab}}
\newcommand{\shcu}{$(\hbar/e)$\,S\,cm$^{-1}$}
\newcommand{\Scm}{S\,cm$^{-1}$}
\newcommand{\EMB}{EuMn$_2$Bi$_2$}

\begin{document}

\title{Magnetic-order control of spin and anomalous Hall transport in the layered antiferromagnet \EMB}

\author{Sundeep Kapila}
\email{sundeep.kapila@swasth.org}
\thanks{Corresponding author.}
\affiliation{Department of Electrical Engineering, Indian Institute of Technology Bombay, Mumbai 400076, India}
\author{Bhaskaran Muralidharan}
\email{bm@ee.iitb.ac.in}
\thanks{Corresponding author.}
\affiliation{Department of Electrical Engineering, Indian Institute of Technology Bombay, Mumbai 400076, India}

\date{\today}

\begin{abstract}
\EMB{} is a predicted layered antiferromagnet in which three magnetic orders lie within 3~meV per formula unit of
one another. From relativistic DFT$+U$, maximally localized Wannier functions and Kubo and Boltzmann transport, we
compute the full intrinsic spin Hall conductivity (SHC) tensor, the anomalous Hall conductivity (AHC), the charge
conductivity and the spin Hall angle of four magnetic orders as a function of carrier density. In the orders with the
ground-state Eu stacking, hole doping raises $\sigma^{z}_{xy}$ three- to fivefold, from $\approx$40--70 to
$\sim$200~\shcu{} at $10^{21}$~holes\,cm$^{-3}$, independent of the Mn moment direction, while electron doping
suppresses it. The Eu and Mn stacking, not the moment direction, controls the response: ferromagnetic Eu layers move
the spin Hall response from the in-plane to the out-of-plane geometry and are the only order with an anomalous Hall
effect ($\sigma_{yz}\approx-20$~\Scm{} at charge neutrality, up to $-62$~\Scm{} on light hole doping, changing
sign at $1.7\times10^{20}$~electrons\,cm$^{-3}$), and G-type Mn stacking
suppresses the $c$-axis conductivity three- to fourfold. For $4.5\times10^{20}$--$10^{21}$~holes\,cm$^{-3}$ and a
relaxation time of 10~fs the spin Hall angles reach 5--11\% in plane and 11--28\% out of plane. The anomalous Hall
effect is thus an electrical fingerprint of the Eu order, and p-type \EMB{} is a candidate for magnetically
switchable spin--charge conversion.
\end{abstract}

\maketitle

\section{Introduction}
\begin{figure*}[t]
\includegraphics[width=\textwidth]{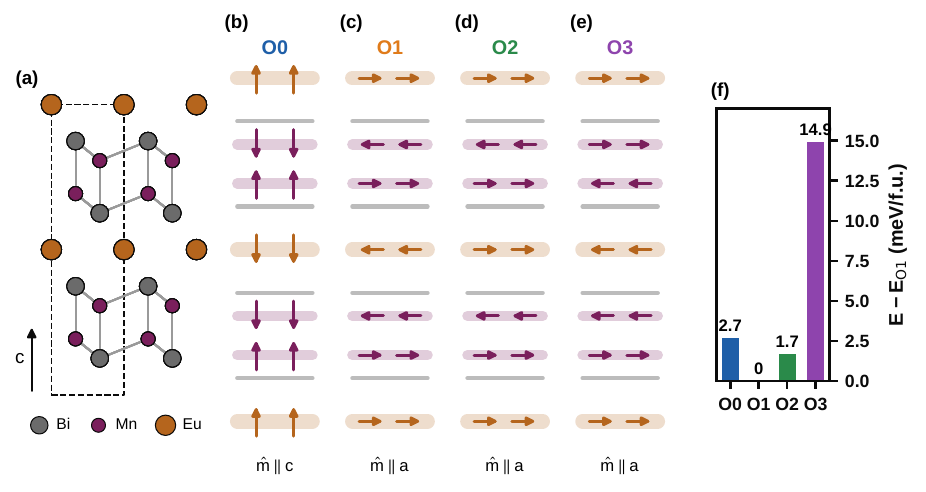}
\caption{\label{fig:orders}Crystal structure and magnetic orders of \EMB{}. (a) The relaxed cell used for all four orders
($a=4.679$~\AA, $c=16.219$~\AA, two formula units) viewed along $a$; dashed lines: cell, grey lines: Mn--Bi bonds
(2.91--2.94~\AA). Each [Mn$_2$Bi$_2$] slab holds a puckered Mn bilayer between two Bi sheets, and the slabs are
separated by triangular Eu layers. (b)--(e) Moment arrangement of O0--O3, layer by layer on the height scale of (a)
(orange: Eu, purple: Mn, grey: Bi sheets, which carry no moment). The moments point along $c$ in O0 and along $a$ in
O1--O3 (drawn horizontally). In every order the moments are parallel within each Eu or Mn sheet and antiparallel
between the two Mn sheets of a slab. O0 and O1 (A-type Eu, C-type Mn) differ only in the moment direction; O2
has ferromagnetic Eu; O3 has G-type Mn stacking (the second Mn slab reversed). (f) Total energy per
formula unit relative to the ground state O1 (relativistic DFT$+U$).}
\end{figure*}
The spin Hall effect converts a charge current into a transverse spin current and underlies spin--orbit-torque
switching in spintronic devices~\cite{Sinova2015}. Its intrinsic part is a property of the band structure: it is set
by the spin Berry curvature of the occupied states and can be computed from first
principles~\cite{Guo2008,Qiao2018,Ryoo2019}. In magnetic materials the spin Hall response depends on the magnetic
order through the symmetries the order keeps or breaks~\cite{Seemann2015}, and antiferromagnets can in addition show
an anomalous Hall effect when no combination of time reversal and a crystal operation maps the order onto
itself~\cite{Nakatsuji2015,Smejkal2022}. A material whose magnetic order can be switched between nearly degenerate
states therefore offers a way to switch its spin--charge conversion.

The Zintl-phase family $AM_2X_2$ (trigonal CaAl$_2$Si$_2$ structure) combines magnetic $A$ and $M$ sublattices with
heavy pnictogens. Its Bi member \EMB{} has not been synthesized; first-principles studies predict it to be dynamically
stable, with antiferromagnetic Eu and Mn sublattices and topological band features near the Fermi
level~\cite{Choudhury2024,Sagar2026}. The two studies agree on the arrangement of the moments but not on their
direction (along $c$ in Ref.~\cite{Sagar2026}, in plane in Ref.~\cite{Choudhury2024}), and no transport coefficients
have been reported.

Here we compute the intrinsic SHC tensor, the AHC, the charge conductivity and the spin Hall angle of \EMB{} for four
magnetic orders and as a function of hole and electron doping. We find three results. First, hole doping raises the intrinsic
SHC three- to fivefold in the orders with antiparallel Eu layers, to $\approx200$~\shcu{} at $10^{21}$~holes\,cm$^{-3}$,
because the hybridized Bi~$p$--Mn~$d$ band at the top of the valence band, near the $\Gamma$--A line, carries a large
spin Berry curvature; the direction of the moments changes the orbital make-up of this band but hardly the size of the
response. Second, the stacking of the Eu and Mn layers, not the moment direction, shapes the tensor: ferromagnetic Eu
moves the response to the out-of-plane component $\sigma^{x}_{yz}$ and is the only order with an anomalous Hall
effect, whose size and sign follow the doping, while G-type Mn stacking cuts the $c$-axis conductivity three- to
fourfold. Third, for $4.5\times10^{20}$--$10^{21}$~holes\,cm$^{-3}$ and a relaxation time of 10~fs the spin Hall
angles reach 5--11\% in plane and 11--28\% out of plane, comparable to or above those of Pt.

\section{Methods}
\begin{figure*}[t]
\includegraphics[width=\textwidth]{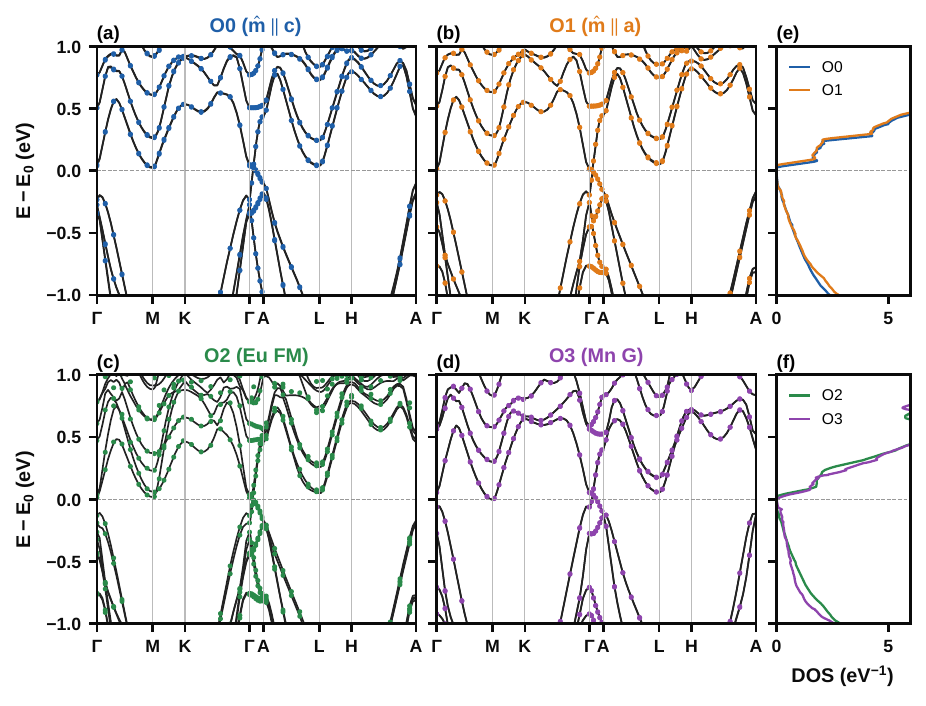}
\caption{\label{fig:bands}Electronic structure of the four orders near the gap. (a)--(d) Relativistic DFT$+U$ bands (black
lines) and Wannier-interpolated bands (symbols, every third $k$ point) of O0--O3 along
$\Gamma$--M--K--$\Gamma$--A--L--H--A. Energies are relative to the neutral point $E_0$ of each order (dashed line;
Supplemental Material, Table~S2). (e), (f) Density of states of the Wannier models (tetrahedron method,
$24\times24\times8$ mesh) of O0, O1 and O2, O3, from which the carrier densities in
Figs.~\ref{fig:shc}--\ref{fig:angle} are counted.}
\end{figure*}
\paragraph*{Electronic structure.}
DFT calculations used Quantum ESPRESSO~\cite{Giannozzi2009,Giannozzi2017} with the PBE functional, fully relativistic
norm-conserving PseudoDojo potentials for Mn and Bi~\cite{vanSetten2018}, a PAW potential for Eu (Eu~$4f$ in the
valence)~\cite{Topsakal2014}, and DFT$+U$ on orthogonalized atomic orbitals with $U=6.32$~eV (Eu~$4f$) and
$U=4.16$~eV (Mn~$3d$), the linear-response values of Ref.~\cite{Sagar2026}. Plane-wave cutoffs were 85~Ry
(wavefunctions) and 680~Ry (density), with an $8\times8\times2$ $k$ mesh and Marzari--Vanderbilt smearing of
0.02~Ry. The cell contains two formula units ($1\times1\times2$ along $c$, needed for the Eu antiferromagnetic
stacking). Lattice parameters and positions were relaxed for the O0 order (collinear PBE$+U$, 100/800~Ry, residual
pressure 0.1~kbar, forces below $10^{-3}$~Ry/bohr): $a=4.679$~\AA{} and $c=16.219$~\AA{} (8.109~\AA{} per formula
unit), 1.3\% and 2.9\% larger than the PBE$+U$ values of Ref.~\cite{Sagar2026}. All four orders use this cell.
Spin--orbit coupling is included self-consistently in all transport calculations.

\paragraph*{Magnetic orders.}
All orders have Eu moments ferromagnetic within each Eu layer and Mn moments antiparallel within each Mn bilayer
(Fig.~\ref{fig:orders}). They differ in the stacking and direction:
O0, Eu A-type (Eu layers alternate) and Mn C-type (Mn layers parallel between blocks), moments along $c$;
O1, the same arrangement with moments in plane along $a$;
O2, as O1 but with all Eu layers parallel (ferromagnetic Eu, as in a field that polarises Eu);
O3, as O1 but with G-type Mn stacking (Mn layers antiparallel between blocks).
O0, O1 and O3 are symmetric under the product of inversion and time reversal ($\mathcal{PT}$), which forbids the AHC
and makes every band doubly degenerate; O2 breaks $\mathcal{PT}$.

\paragraph*{Wannier models.}
For each order, 128 spinor Wannier functions (Eu $d,f$; Mn $s,d$; Bi $s,p$) were constructed with
Wannier90~3.1~\cite{Pizzi2020,Marzari1997,Souza2001} on an $8\times8\times3$ mesh, with the frozen window up to
2.0~eV above $E_F$ (1.0~eV for O2; Supplemental Material, Sec.~S1). Within $\pm0.5$~eV of $E_F$ the Wannier bands reproduce
DFT to 1.1--3.5~meV RMS (largest deviation 4--12~meV; Supplemental Material, Table~S2).

\paragraph*{Hall conductivities.}
The intrinsic SHC
\begin{equation}
\shc = -\frac{e^2}{\hbar}\frac{1}{V N_k}\sum_{n\mathbf{k}} f_{n\mathbf{k}}\,\Omega^{s}_{n,ab}(\mathbf{k}),
\end{equation}
with the spin Berry curvature $\Omega^{s}_{n,ab}$ built from the spin current $\tfrac12\{\hat s_s,\hat v_a\}$, and the
AHC were computed with WannierBerri~26.11~\cite{Tsirkin2021}, driven by recipes of PRAYOGA~1.0.0rc1 (the release
candidate of v1.0.0~\cite{PRAYOGApaper,PRAYOGAv100}), from each Wannier run's own matrix elements (including the
Wannier spin matrices), using the spin-current approximation of Ref.~\cite{Qiao2018}, a $48\times48\times12$ mesh with
three levels of adaptive refinement, and $k_BT=0.01$~eV. With adaptive refinement the results depend on how the
mesh is split into batches for the Fourier transform at the level of a few \shcu; all runs use batches of
$8\times8\times3$, except the O2 AHC ($16\times16\times6$). We report $\shc$ for spin $s$, spin current along $a$ and
electric field along $b$, in \shcu. Band pairs closer than a degeneracy threshold are excluded from the interband sum:
0.01~eV for the $\mathcal{PT}$-symmetric orders, whose bands are exact pairs, and 0.001~eV for O2, whose bands are not
paired. For O2, $10^{-4}$~eV produces a spurious feature at $-0.44$~eV that breaks the symmetry of the order, and
0.01~eV drops genuine interband terms on the hole side (20--50\% of the in-plane-spin components at
$4.5\times10^{20}$~holes\,cm$^{-3}$, where $10^{-3}$ and $10^{-4}$~eV agree within 6~\shcu). The AHC hardly depends
on the threshold (correlation $\geq0.96$ over energy) except at the neutral point (Supplemental Material, Secs.~S7
and S8). The
SHC and AHC were computed without symmetrization, because the symmetrization in WannierBerri~1.8 does not preserve
the SHC tensor of these magnetic orders and, for O2, gives an AHC of the wrong sign; symmetry-forbidden components then measure
the numerical noise (below 2--11~\shcu{} within $\pm1$~eV; Supplemental Material, Table~S2). A native implementation in PRAYOGA~\cite{PRAYOGApaper,PRAYOGAv100} using
the same Wannier Hamiltonian reproduces the WannierBerri tensors of O0, O1 and O3 with correlations of 0.94--1.00 for
all sizeable components.

\paragraph*{Doping and transport.}
Doping is treated in the rigid-band approximation. Carrier densities are counted from the charge-neutral point (the
middle of the gap or pseudogap) using the tetrahedron density of states of each Wannier model ($24\times24\times8$).
The charge conductivity and Seebeck coefficient were obtained from Boltzmann theory with a constant relaxation time
$\tau=10$~fs using BoltzWann~\cite{Pizzi2014} ($48\times48\times12$, 300~K), checked against the native
implementation in PRAYOGA~\cite{PRAYOGApaper,PRAYOGAv100} (ratio 1.000 for O0). The Supplemental Material~\cite{SM} gives the
Wannier models, the convergence and threshold checks, the comparison of WannierBerri with the native implementation
and further components of the SHC tensor. The spin Hall angle is $\theta^{s}_{ab}=(2e/\hbar)\,\shc/\sigma_{bb}$. Because
the intrinsic SHC does not depend on $\tau$ while $\sigma\propto\tau$, $\theta\propto1/\tau$; we give $\theta$ at
$\tau=10$~fs and, on the right axes of Fig.~\ref{fig:angle}, the $\tau$-independent product $\theta\tau$.

\section{Results}

\subsection{Magnetic orders and electronic structure}
O1 is the ground state; O2 and O0 lie 1.7 and 2.7~meV per formula unit higher, and O3 14.9~meV
[Fig.~\ref{fig:orders}(f)]. The near-degeneracy of O0, O1 and O2 means that the moment direction and the Eu stacking
can be changed by modest fields or strain, which motivates comparing their transport. The moments hardly depend on the
order (Eu 6.96--6.97~$\mu_B$, Mn 4.61--4.63~$\mu_B$); O2 carries the net Eu moment, 7.0~$\mu_B$ per formula unit. All
orders have a small gap or pseudogap just above $E_F$, and with spin--orbit coupling the valence and conduction bands
approach within 21~meV along $\Gamma$--A (Fig.~\ref{fig:bands}), close to the Weyl points reported in
Ref.~\cite{Sagar2026}. This region near the zone centre carries the Hall responses below. Energies, moments, neutral
points and the accuracy of the Wannier models are listed in Table~S2 of the Supplemental Material~\cite{SM}.

\begin{figure}[t]
\includegraphics[width=\columnwidth]{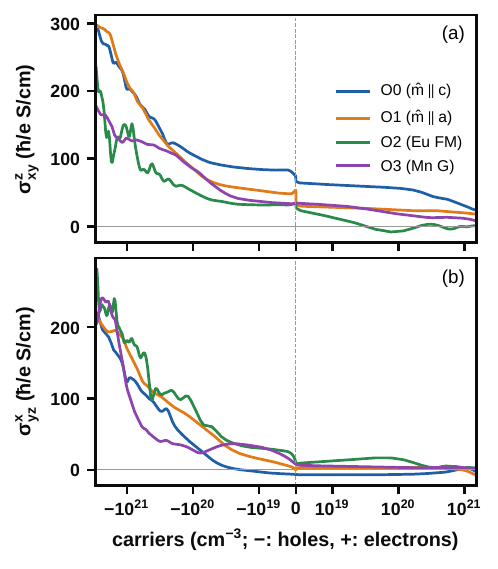}
\caption{\label{fig:shc}Intrinsic spin Hall conductivity against carrier density in the rigid-band approximation.
(a) $\sigma^{z}_{xy}$ (spin along $z$, spin current along $x$, electric field along $y$) and (b) $\sigma^{x}_{yz}$ of
the four orders (WannierBerri, $48\times48\times12$ mesh with three levels of adaptive refinement,
$k_BT=0.01$~eV). Negative densities are holes and positive ones electrons, counted from the neutral point of each
order; the axis is linear within $\pm10^{19}$~cm$^{-3}$ and logarithmic beyond. The values, the partners related by
the threefold axis and the full tensor are in the Supplemental Material (Tables~S3, S4 and Fig.~S1).}
\end{figure}

\subsection{Spin Hall conductivity and doping}
Hole doping raises the intrinsic SHC in every order (Fig.~\ref{fig:shc}). In the two orders with the ground-state
stacking, $\sigma^{z}_{xy}$ grows from 71 (O0) and 46 (O1) at charge neutrality to 155--162 at
$4.5\times10^{20}$ and 202--212~\shcu{} at $10^{21}$~holes\,cm$^{-3}$; rotating the moments from $c$ (O0) to $a$ (O1)
changes the hole-side values by at most 5\%. Electron doping lowers $\sigma^{z}_{xy}$ to 0--30~\shcu.

The reason is where the holes go. At least 98\% of the hole-side change comes from the uppermost valence bands within
$0.15|\mathbf{b}_1|$ of the $\Gamma$--A line, a hybridized Bi~$p$--Mn~$d$ band in which spin--orbit coupling mixes
states across the small gap and gives a large spin Berry curvature of one sign; electrons instead fill pockets at M and
L, away from this region. The moment direction changes the orbital make-up of this band (Bi~$p$ dominates for moments
along $c$, Mn~$d$ and Bi~$p$ share it for moments in plane) but hardly the total (Supplemental Material, Sec.~S4 and
Table~S5).

The stacking changes the response more than the moment direction does. Ferromagnetic Eu (O2) moves it from
$\sigma^{z}_{xy}$ (88--142~\shcu{} at $4.5\times10^{20}$--$10^{21}$~holes\,cm$^{-3}$) to $\sigma^{x}_{yz}$
(112--181~\shcu, the largest of the four orders at $10^{21}$~holes\,cm$^{-3}$), and G-type Mn stacking (O3) lowers
both. Near charge neutrality the values depend on where the neutral point sits in the 20-meV gap and on the
sampling of the gap edges; Table~\ref{tab:summary} gives their ranges. When hole doped, the
tensor has three comparable independent components, $\sigma^{z}_{xy}$, $\sigma^{x}_{yz}$ and $\sigma^{x}_{zy}$; the
in-plane moments of O1--O3 split the partners that the threefold axis keeps equal in O0 (Supplemental Material,
Sec.~S3).

\begin{figure}[t]
\includegraphics[width=\columnwidth]{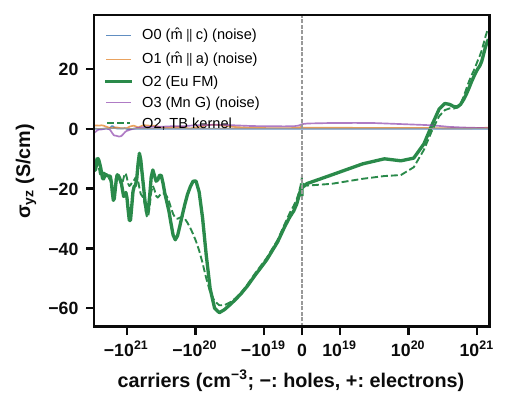}
\caption{\label{fig:ahc}Anomalous Hall conductivity $\sigma_{yz}$ against carrier density (rigid band, $k_BT=0.01$~eV).
Only O2, with ferromagnetic Eu, breaks $\mathcal{PT}$ and has a finite AHC (thick line); with the moments along $a$
this is the only allowed component (WannierBerri with the Wannier position matrices, unsymmetrized, degeneracy
threshold $10^{-3}$~eV). Dashed: the same from the native implementation, which uses only the derivatives of the
Wannier Hamiltonian. For O0, O1 and O3 the computed values (thin lines) stay within the numerical noise.}
\end{figure}

\begin{figure*}[t]
\includegraphics[width=\textwidth]{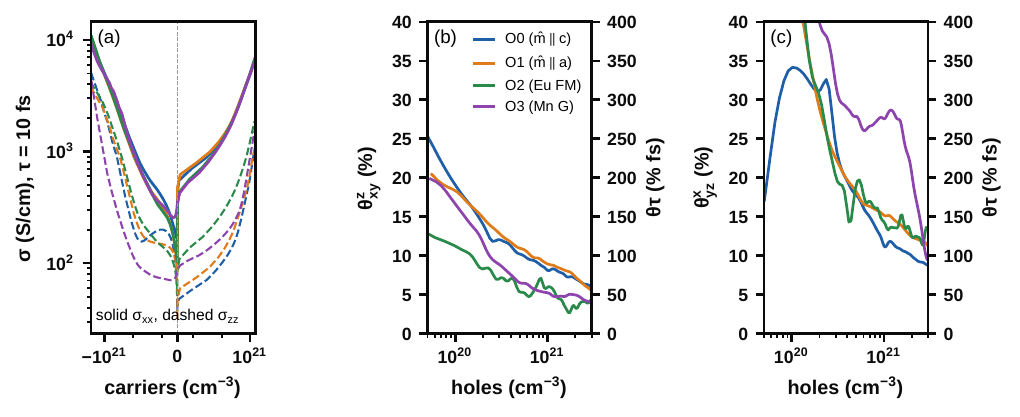}
\caption{\label{fig:angle}Charge transport and spin Hall angles. (a) In-plane ($\sigma_{xx}$, solid) and out-of-plane
($\sigma_{zz}$, dashed) conductivity of the four orders against carrier density (Boltzmann theory with a constant
relaxation time $\tau=10$~fs, 300~K). (b) In-plane spin Hall angle $\theta^{z}_{xy}=(2e/\hbar)\,\sigma^{z}_{xy}/
\sigma_{yy}$ and (c) out-of-plane angle $\theta^{x}_{yz}=(2e/\hbar)\,\sigma^{x}_{yz}/\sigma_{zz}$ against hole
density. Left axes: $\theta$ for $\tau=10$~fs; right axes: the $\tau$-independent product $\theta\tau$, from which
$\theta$ follows for any other relaxation time.}
\end{figure*}

\subsection{Anomalous Hall effect as a fingerprint of the Eu order}
$\mathcal{PT}$ symmetry forbids the AHC in O0, O1 and O3; their computed values stay at the numerical noise
(1--6~\Scm). Ferromagnetic Eu (O2) breaks $\mathcal{PT}$, and with the moments along $a$ only $\sigma_{yz}$ is allowed
(Fig.~\ref{fig:ahc}). It is $-22$~\Scm{} at the neutral point ($-12$ to $-22$~\Scm{} depending on the degeneracy
threshold), deepens to $-62$~\Scm{} at
$5\times10^{19}$~holes\,cm$^{-3}$, returns to about $-20$~\Scm{} at $4.5\times10^{20}$--$10^{21}$~holes\,cm$^{-3}$ (between $-8$ and $-31$~\Scm{}
in this range, where it oscillates with the doping),
and changes sign at $1.7\times10^{20}$~electrons\,cm$^{-3}$, reaching $+20$~\Scm{} at $10^{21}$. The native
implementation gives the same curve (correlation 0.98).

The reason is that ferromagnetic Eu splits the band pairs that $\mathcal{PT}$ keeps degenerate in the other orders.
The curvatures of the split pairs nearly cancel deep in the Fermi sea, so $\sigma_{yz}$ comes from the exchange-split
band edges: the uppermost valence pair near $\Gamma$ on the hole side and the conduction pockets at M and L on the
electron side, both with Eu~$4f$ weight through which the Eu exchange field enters (Supplemental Material, Sec.~S5).
Its size and sign therefore follow the doping, and a finite $\sigma_{yz}$ identifies ferromagnetic Eu stacking.

\subsection{Charge transport and spin Hall angle}
At $4.5\times10^{20}$~holes\,cm$^{-3}$ and $\tau=10$~fs the in-plane conductivity is 2800--3300~\Scm{} in all orders,
while $\sigma_{zz}$ is 1080--1450~\Scm{} for O0--O2 and only 356~\Scm{} for O3: G-type Mn stacking weakens the
interlayer hopping (Fig.~\ref{fig:angle}). For $4.5\times10^{20}$--$10^{21}$~holes\,cm$^{-3}$ the in-plane spin Hall
angle $\theta^{z}_{xy}$ is 8--11\% for O0 and O1 and 5--7\% for O2 and O3, and the out-of-plane angle
$\theta^{x}_{yz}$ is 11--19\% for O0--O2 and 28\% for O3, whose SHC falls less than its $\sigma_{zz}$. These values are
comparable to or above those of Pt ($\approx$6--8\% in spin-torque experiments~\cite{Liu2011}). They scale as
$1/\tau$, but the ratios between orders do not (Supplemental Material, Sec.~S6, with the Seebeck coefficients).

\begin{table*}[t]
\caption{\label{tab:summary}Summary of the four magnetic orders of \EMB{}: energy per formula unit relative to the
ground state O1, moment direction $\hat m$, whether $\mathcal{PT}$ is a symmetry, intrinsic SHC (\shcu) and AHC
$\sigma_{yz}$ (\Scm) at the neutral point and at $4.5\times10^{20}$~holes\,cm$^{-3}$, conductivity anisotropy
$\sigma_{zz}/\sigma_{xx}$ and spin Hall angles $\theta^{z}_{xy}$ / $\theta^{x}_{yz}$ ($\tau=10$~fs, 300~K) at
$4.5\times10^{20}$~holes\,cm$^{-3}$. ``--'': forbidden by $\mathcal{PT}$. The neutral-point SHC depends on the
position of the neutral point in the gap ($\pm0.01$~eV), the $k$ sampling (mesh and batch) and, for O1 and O2, the
degeneracy threshold: $\sigma^{z}_{xy}$ 69--73 (O0), 36--50 (O1), 23--34 (O2), 29--34 (O3); $\sigma^{x}_{yz}$ $-7$ (O0),
0--1 (O1), 8--12 (O2), 6--10 (O3) \shcu{} (Supplemental Material, Sec.~S3).}
\begin{ruledtabular}
\begin{tabular}{lcccccccc}
Order & $\Delta E$ (meV/f.u.) & $\hat m$ & $\mathcal{PT}$ & $\sigma^{z}_{xy}$ & $\sigma^{x}_{yz}$ & $\sigma_{yz}$ (AHC) &
$\sigma_{zz}/\sigma_{xx}$ & $\theta^{z}_{xy}$ / $\theta^{x}_{yz}$ (\%) \\
 & & & & neutral / holes & neutral / holes & neutral / holes & & \\
\hline
O0 & 2.7 & $c$ & yes & 71 / 162 & $-7$ / 99 & -- & 0.35 & 10.5 / 18.4 \\
O1 & 0 & $a$ & yes & 46 / 155 & 0 / 113 & -- & 0.43 & 11.2 / 18.9 \\
O2 & 1.7 & $a$ & no & 31 / 88 & 8 / 112 & $-22$ / $-19$ & 0.51 & 6.4 / 15.4 \\
O3 & 14.9 & $a$ & yes & 34 / 121 & 8 / 50 & -- & 0.11 & 7.0 / 28.1 \\
\end{tabular}
\end{ruledtabular}
\end{table*}

\section{Discussion}
Table~\ref{tab:summary} collects the main results for the four orders.

\paragraph*{Why hole doping.}
In all four orders the holes empty the top of a valence band that carries a large spin Berry curvature of one sign,
whereas the electrons fill conduction-band minima away from it. The direction of the moments changes how much Mn~$d$
and Eu~$f$ character this band carries, yet the totals of O0 and O1 agree within 5\%: the hole-side SHC is a property
of the Bi--Mn layer, and the magnetic order enters through the band pairing and the interlayer coupling.

\paragraph*{Why the stacking matters.}
O0, O1 and O3 keep $\mathcal{PT}$, so every band is a degenerate pair, the AHC vanishes and only the spin Hall
response survives. Ferromagnetic Eu breaks $\mathcal{PT}$: it splits the pairs, which removes the cancellation between
partners and gives the AHC, and it redistributes the spin Berry curvature from $\sigma^{z}_{xy}$ to $\sigma^{x}_{yz}$.
G-type Mn stacking reverses the moments of every second slab, so a carrier moving along $c$ meets Mn layers of
opposite polarization; the interlayer hopping of each spin is reduced, $\sigma_{zz}$ drops three- to fourfold and
the out-of-plane spin Hall angle rises to 28\%, because the SHC falls less than the conductivity.

\paragraph*{A fingerprint of the Eu order.}
O1, O2 and O0 lie within 3~meV per formula unit, so modest fields or strain can be expected to change the order. An
in-plane field along $a$ that aligns the Eu layers turns O1 into O2; only then does $\sigma_{yz}$ appear: $-22$~\Scm{} at charge neutrality, down to $-62$~\Scm{} at
$5\times10^{19}$ and about $-20$~\Scm{} at $4.5\times10^{20}$--$10^{21}$~holes\,cm$^{-3}$, and of opposite sign
above $1.7\times10^{20}$~electrons\,cm$^{-3}$.
Together with the shift of the spin Hall response from $\sigma^{z}_{xy}$ to $\sigma^{x}_{yz}$, the AHC therefore reads
out the Eu stacking electrically. The field needed to polarize Eu, which depends on the interlayer Eu--Eu exchange, is
not computed here.

\paragraph*{Towards experiments.}
\EMB{} has not been made, but CaMn$_2$Bi$_2$ crystallizes in the same structure~\cite{Gibson2015}, and hole doping by
substituting K for Eu turns insulating EuMn$_2$As$_2$ metallic~\cite{Anand2016}. With 153.8~\AA$^3$ per formula unit,
$4.5\times10^{20}$ and $10^{21}$~holes\,cm$^{-3}$ correspond to 0.07 and 0.15 holes per formula unit, i.e.\
Eu$_{1-x}$K$_x$Mn$_2$Bi$_2$ with $x\approx0.07$--0.15, the range already reached in the arsenide. Which component an
experiment sees depends on the film orientation: in spin-torque ferromagnetic resonance or spin pumping~\cite{Liu2011}
the spin current flows along the film normal and the charge current in plane. For films grown along $c$ this selects
$\sigma^{x}_{zy}$ and $\sigma^{y}_{zx}$, of similar size to $\sigma^{x}_{yz}$ (Supplemental Material, Table~S4); for
films with $c$ in plane it selects $\sigma^{z}_{xy}$. The large out-of-plane angle $\theta^{x}_{yz}$ itself, for a
current along $c$, applies to vertical (current-perpendicular-to-plane) structures.

\paragraph*{Limits.}
The doping is treated in the rigid-band approximation; K substitution adds disorder and may shift the bands. The
conductivity uses a constant relaxation time, so the angles scale as $1/\tau$; for $\hbar/\tau$ above the spin--orbit
splittings near the band edges (here $\hbar/\tau\approx66$~meV at 10~fs) the intrinsic SHC itself
decreases~\cite{Tanaka2008}. Only the intrinsic contribution is computed; skew and side-jump scattering can add to it
in doped samples. O2 and O3 use the relaxed cell of O0, and the results depend on the Hubbard $U$ values, here from
linear response. The calculations are at zero temperature, with fully ordered moments.

\section{Conclusions}
Relativistic DFT$+U$ and Wannier interpolation predict that \EMB{} is a hole-dopable spin Hall material whose response
is set by its magnetic order. Hole doping raises the intrinsic SHC to $\approx200$~\shcu{} through the Bi~$p$--Mn~$d$
band at the top of the valence band, giving spin Hall angles of 5--11\% in plane and 11--28\% out of plane for
$\tau=10$~fs. Ferromagnetic Eu layers, close in energy to the ground state, move the spin Hall response out of plane
and switch on an anomalous Hall effect from the exchange-split band edges, an electrical fingerprint of the Eu order
that makes p-type \EMB{} a candidate for magnetically switchable spin--charge conversion.

\section*{Data availability}
The data that support the findings of this article are openly available on Zenodo~\cite{EuMn2Bi2Data},
doi:\href{https://doi.org/10.5281/zenodo.25827556}{10.5281/zenodo.25827556} (CC BY 4.0): the PRAYOGA recipes, the
Wannier runs and the transport results of the four magnetic orders O0--O3. PRAYOGA v1.0.0 is available at
doi:\href{https://doi.org/10.5281/zenodo.25827351}{10.5281/zenodo.25827351}~\cite{PRAYOGAv100}.

\begin{acknowledgments}
B.M. acknowledges funding from the Department of Science and Technology (DST), Government of India (GoI), under the National Quantum Mission (NQM), through Grant no. DST/QTC/NQM/QMD/2024/4, the Institute of Eminence Grant from IIT Bombay, through Grant no. RD/0523-IOE00I0-139 and the Inani Chair Professorship fund, through Grant No. DO/2024-INAN/001-001. S.K. acknowledges funding from DST, GoI under the NQM and the Swasth Research Fellowship.
\end{acknowledgments}

\bibliography{refs}

\clearpage
\onecolumngrid
\setcounter{section}{0}\setcounter{figure}{0}\setcounter{table}{0}\setcounter{equation}{0}
\renewcommand{\thefigure}{S\arabic{figure}}
\renewcommand{\thetable}{S\arabic{table}}
\renewcommand{\theequation}{S\arabic{equation}}
\renewcommand{\thesection}{S\arabic{section}}
\begin{center}
{\large\bfseries Supplemental Material for ``Magnetic-order control of spin and anomalous Hall transport in the layered antiferromagnet \EMB''}\\[0.5em]
Sundeep Kapila and Bhaskaran Muralidharan\\
\textit{Department of Electrical Engineering, Indian Institute of Technology Bombay, Mumbai 400076, India}
\end{center}
\vspace{1em}

This Supplemental Material gives the computational details (Sec.~\ref{sec:details}) and the results that support
the main text: the magnetic orders and the accuracy of the Wannier models (Sec.~\ref{sec:orders}), the full spin Hall
tensor and its dependence on carrier density (Sec.~\ref{sec:tensor}), the band and orbital origin of the spin Hall
conductivity (Sec.~\ref{sec:origin}) and of the anomalous Hall conductivity of O2 (Sec.~\ref{sec:ahc}), and the charge
transport and spin Hall angles (Sec.~\ref{sec:transport}). Sections~\ref{sec:degen}--\ref{sec:native} describe the
numerical checks behind three choices made in the main text: the degeneracy threshold used for O2, the decision not
to symmetrize the WannierBerri calculations, and the comparison of WannierBerri with an independent implementation.

\section{Computational details}\label{sec:details}
\paragraph*{DFT.} All orders use the cell relaxed for O0 ($a=4.679$~\AA, $c=16.219$~\AA, two formula units),
PBE$+U$ with $U=6.32$~eV (Eu~$4f$) and 4.16~eV (Mn~$3d$) on orthogonalized atomic orbitals, fully relativistic
PseudoDojo potentials for Mn and Bi and a PAW potential for Eu, cutoffs of 85/680~Ry, an $8\times8\times2$ mesh and
Marzari--Vanderbilt smearing of 0.02~Ry, with spin--orbit coupling included self-consistently. The moments start in
the arrangement of each order (Fig.~1 of the main text) and keep their directions in the converged solution. The
sphere-integrated spin moments are 6.96--6.97~$\mu_B$ (Eu) and 4.61--4.63~$\mu_B$ (Mn) in all orders; Bi carries
at most 0.04~$\mu_B$.

\paragraph*{Wannier functions.} Each order uses the same projections and windows (Table~\ref{tab:w90}): 128 spinor
Wannier functions (Eu $d,f$ on both Eu sites; Mn $s,d$ on both Mn sites; Bi $s,p$), bands 1--88 (semicore) excluded,
210 bands in the disentanglement, outer window $-11.6$ to $+14.0$~eV and an $8\times8\times3$ mesh, with a
disentanglement tolerance of $10^{-9}$. For O2 the frozen window ends at $+1.0$~eV above $E_F$ instead of $+2.0$~eV.
With the frozen window up to $+2.0$~eV, three O2 runs (4000/3000 and twice 10000/5000 disentanglement/localization
iterations) did not reach maximally localized functions: two or three Wannier functions kept spreads of 15~\AA$^2$,
the total spread was 283--293~\AA$^2$ with a gauge-dependent part $\Omega_D=13$--14~\AA$^2$, and the localization
gradient stayed at about 0.5. Lowering the top of the frozen window to $+1.0$~eV gave a total spread of 214~\AA$^2$
($\Omega_D=0.16$~\AA$^2$), all spreads below 2.8~\AA$^2$ and a path band error in the frozen window of 3.9~meV RMS
(6--7~meV for the $+2.0$~eV runs). The O2 model reproduces the DFT bands to 3.5~meV RMS (12~meV largest) within $\pm0.5$~eV of $E_F$
and to 1.8~meV RMS (18~meV largest) from $-3$ to $+0.7$~eV; above $+1$~eV, outside the energy range used in this work,
deviations reach 0.2~eV.

\begin{table}[h]
\caption{\label{tab:w90}Wannier models of the four orders. $E_F$: Fermi level of the DFT run; $E_0$: neutral point
(middle of the gap or pseudogap) relative to $E_F$; band error of the Wannier bands against DFT within $\pm0.5$~eV of
$E_F$ (RMS / largest).}
\begin{ruledtabular}
\begin{tabular}{lcccccc}
Order & $E_F$ (eV) & $E_0-E_F$ (eV) & frozen window top & iterations (dis. / loc.) & options & band error (meV) \\
\hline
O0 & 10.1945 & $+0.16$ & $+2.0$~eV & 4000 / 3000 & -- & 1.6 / 6.1 \\
O1 & 10.1799 & $+0.16$ & $+2.0$~eV & 4000 / 3000 & -- & 1.3 / 5.6 \\
O2 & 10.175  & $+0.16$ & $+1.0$~eV & 10000 / 5000 & WS distance, guiding centres & 3.5 / 12 \\
O3 & 10.2634 & $+0.12$ & $+2.0$~eV & 4000 / 3000 & -- & 1.1 / 4.3 \\
\end{tabular}
\end{ruledtabular}
\end{table}

\paragraph*{Neutral point and carriers.} The neutral point lies in a near-gap (O0, O1, O2; for O2 between $+0.14$ and
$+0.19$~eV) or a pseudogap (O3, $+0.09$ to $+0.13$~eV) of the tetrahedron density of states ($24\times24\times8$). The
tetrahedra leave a deficit of 0.002--0.006 electrons per cell in this low-density region, so the electron count of the
neutral cell (66) is reached only at the conduction-band edge; we therefore take the middle of the gap as the neutral
point and count carriers from it.

\paragraph*{Transport runs.} The SHC, AHC and Boltzmann results are the recipe runs of PRAYOGA~1.0.0rc1, the release
candidate of v1.0.0~\cite{PRAYOGApaper,PRAYOGAv100}, with WannierBerri~26.11 and postw90; recipes, inputs and results
are in the data set~\cite{EuMn2Bi2Data}. Each recipe records the model hash of its Wannier run and checks reference
values. With adaptive refinement a result depends at the level of a few \shcu{} on how the $k$ mesh is split into
batches for the Fourier transform; the SHC runs and the AHC runs of O0, O1 and O3 use $8\times8\times3$, the O2 AHC
$16\times16\times6$.

\paragraph*{Convergence in $k$.} For O0 a $64\times64\times16$ mesh changes $\sigma^{z}_{xy}$ by at most 1~\shcu{}
near the neutral point (11~\shcu{} deep in the valence band) relative to the $48\times48\times12$ mesh with adaptive
refinement used throughout.

\section{Magnetic orders}\label{sec:orders}
Table~\ref{tab:orders} lists the four orders, their neutral points and the accuracy of the Wannier models. O0 and O1
(A-type Eu, C-type Mn) differ only in the moment direction; O2 has ferromagnetic Eu and a net moment of 7.0~$\mu_B$
per formula unit; O3 has G-type Mn stacking. The largest symmetry-forbidden SHC and AHC within $\pm1$~eV of $E_F$
measure the numerical noise of the unsymmetrized calculations (Sec.~\ref{sec:symm}).

\begin{table}[h]
\caption{\label{tab:orders}Magnetic orders of \EMB{}: total energy per formula unit relative to O1, moment direction
$\hat m$, whether $\mathcal{PT}$ is a symmetry, neutral point $E_0$ (middle of the gap or pseudogap) relative to
the DFT Fermi level, error of the Wannier bands against DFT within $\pm0.5$~eV of $E_F$ (RMS / maximum), and the
largest symmetry-forbidden SHC and AHC within $\pm1$~eV, which measure the numerical noise. The forbidden SHC
components follow from the magnetic point group of each order (spin even under time reversal, axial); for the
in-plane moments of O1--O3, components with an even number of $x$ indices are forbidden.}
\begin{ruledtabular}
\begin{tabular}{lcccccc}
Order & $\Delta E$ & $\hat m$ & $\mathcal{PT}$ & $E_0$ & Wannier error & noise SHC / AHC \\
 & (meV/f.u.) & & & (eV) & (meV) & \\
\hline
O0 & 2.7 & $c$ & yes & $+0.16$ & 1.6 / 6.1 & 6.1 / 0.9 \\
O1 & 0 & $a$ & yes & $+0.16$ & 1.3 / 5.6 & 1.8 / 2.6 \\
O2 & 1.7 & $a$ & no & $+0.16$ & 3.5 / 12 & -- / allowed \\
O3 & 14.9 & $a$ & yes & $+0.12$ & 1.1 / 4.3 & 11 / 5.7 \\
\end{tabular}
\end{ruledtabular}
\end{table}

\section{Spin Hall tensor and carrier dependence}\label{sec:tensor}
\begin{figure}[h]
\includegraphics[width=0.85\textwidth]{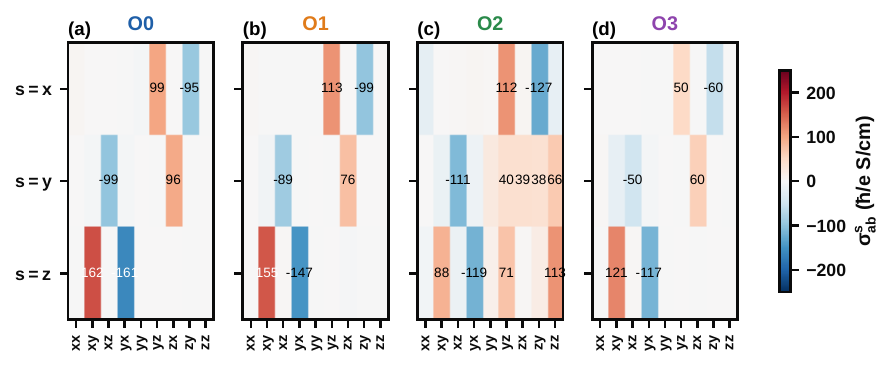}
\caption{\label{fig:tensor}Full SHC tensor $\sigma^{s}_{ab}$ at $4.5\times10^{20}$~holes\,cm$^{-3}$ for (a) O0, (b) O1,
(c) O2 and (d) O3. Rows give the spin direction $s$ and columns the pair $ab$ (spin current along $a$, field along
$b$). Values of at least 30~\shcu{} are printed, and the colour scale saturates at $\pm250$~\shcu. The components
forbidden by symmetry stay at the noise level of Table~\ref{tab:orders}. In O0 the threefold axis makes the partners
equal in magnitude ($\sigma^{z}_{xy}=-\sigma^{z}_{yx}$, $\sigma^{x}_{yz}=-\sigma^{y}_{xz}$); the in-plane moments of
O1--O3 split them.}
\end{figure}

Table~\ref{tab:shc} lists the two main components against carrier density, Fig.~\ref{fig:tensor} the full tensor at
$4.5\times10^{20}$~holes\,cm$^{-3}$, and Table~\ref{tab:xzy} the components $\sigma^{x}_{zy}$ / $\sigma^{y}_{zx}$
(spin current along $c$, field in plane), the ones probed in films grown along $c$.

The full tensor has three comparable independent components when hole doped, $\sigma^{z}_{xy}$, $\sigma^{x}_{yz}$
and $\sigma^{x}_{zy}$ (Fig.~\ref{fig:tensor}, Tables~\ref{tab:shc} and \ref{tab:xzy}). In O0 the partners related by the threefold
axis are equal, as the trigonal symmetry requires~\cite{Seemann2015}; the in-plane moments of O1--O3 break it and
split them (e.g.\ in O3 at $10^{21}$~holes\,cm$^{-3}$ $\sigma^{x}_{yz}=114$ but $\sigma^{y}_{xz}=-50$). $\sigma^{x}_{yz}$
and $\sigma^{x}_{zy}$ differ (spin current in plane versus out of plane), as expected for a layered crystal.

The stacking changes the tensor more than the moment direction does. G-type Mn stacking (O3) lowers the hole-side
$\sigma^{z}_{xy}$ to 121--130 and $\sigma^{x}_{yz}$ to 50--114. Ferromagnetic Eu (O2) lowers $\sigma^{z}_{xy}$ to
88--142 but keeps $\sigma^{x}_{yz}$ at 112--181~\shcu, the largest of the four orders at $10^{21}$~holes\,cm$^{-3}$.
For O2 we use a degeneracy threshold of $10^{-3}$~eV (Sec.~\ref{sec:degen}).

Near charge neutrality the SHC depends on where the neutral point sits in the $\approx20$-meV gap, whose edges are
the near-touching of the bands along $\Gamma$--A, on how the mesh and the adaptive refinement sample these edges, and
on which near-degenerate pairs the threshold excludes. We therefore give the neutral row as a range over
$E_0\pm0.01$~eV, the $k$ sampling (mesh and batch) and, for O1 and O2, the degeneracy threshold:
$\sigma^{z}_{xy}/\sigma^{z}_{yx}$ 69--73 (O0), 36--50 / $-46$ to $-29$ (O1), 23--34 / $-33$ to $-12$ (O2), 29--34 /
$-31$ to $-26$ (O3); $\sigma^{x}_{yz}/\sigma^{y}_{xz}$ 0--1 / 8--11 (O1), 8--12 / 13--17 (O2), 6--10 / 22--23 (O3).
The spin Hall angles at the neutral point, where $\sigma_{bb}$ is small and changes steeply across the gap, vary even
more and are not quoted.

\begin{table}[h]
\caption{\label{tab:shc}Intrinsic SHC (\shcu) against carrier density (negative: holes, positive: electrons; rigid band,
$k_BT=0.01$~eV). O0 obeys the threefold axis, so a single value is given per component. For O1--O3 the partners
related by the threefold axis differ and are listed as $\sigma^{z}_{xy}/\sigma^{z}_{yx}$ and
$\sigma^{x}_{yz}/\sigma^{y}_{xz}$. O2 uses a degeneracy threshold of $10^{-3}$~eV. Neutral row: see the ranges in the text.
$^\dagger$Threshold-sensitive: 42~meV from the $-0.44$~eV threshold feature (Sec.~\ref{sec:degen}); $\sigma^{z}_{xy}/
\sigma^{z}_{yx}$ = 154/$-117$, 142/$-190$ and 125/$-205$ for $10^{-4}$, $10^{-3}$ and $10^{-2}$~eV.
$^\ddagger$$2.6\times10^{21}$~holes\,cm$^{-3}$ depends on the $k$ mesh and batch at every threshold (by up to
50~\shcu{} between a $52\times52\times10$ and the $48\times48\times12$ mesh). At $4.5\times10^{20}$~holes\,cm$^{-3}$
the run shows a sampling artefact in a symmetry-forbidden component ($\sigma^{z}_{zz}$, forbidden by the magnetic point
group $m$); the allowed components are unaffected.}
\begin{ruledtabular}\footnotesize
\begin{tabular}{lccccccccccc}
carriers (cm$^{-3}$) & \multicolumn{2}{c}{O0} & & \multicolumn{2}{c}{O1} & & \multicolumn{2}{c}{O2} & & \multicolumn{2}{c}{O3} \\
 & $\sigma^z_{xy}$ & $\sigma^x_{yz}$ & & $\sigma^z_{xy}/\sigma^z_{yx}$ & $\sigma^x_{yz}/\sigma^y_{xz}$ & & $\sigma^z_{xy}/\sigma^z_{yx}$ & $\sigma^x_{yz}/\sigma^y_{xz}$ & & $\sigma^z_{xy}/\sigma^z_{yx}$ & $\sigma^x_{yz}/\sigma^y_{xz}$ \\
\hline
$-2.6\times10^{21}$ & 282 & 209 & & 294/$-$271 & 208/$-$204 & & 199/$-$233$^\ddagger$ & 222/$-$185$^\ddagger$ & & 167/$-$153 & 229/$-$375 \\
$-1.0\times10^{21}$ & 202 & 123 & & 212/$-$196 & 170/$-$130 & & 142/$-$190$^\dagger$ & 181/$-$112$^\dagger$ & & 130/$-$120 & 114/$-$50 \\
$-4.5\times10^{20}$ & 162 & 99 & & 155/$-$147 & 113/$-$89 & & 88/$-$119$^\ddagger$ & 112/$-$111$^\ddagger$ & & 121/$-$117 & 50/$-$50 \\
$-7\times10^{19}$ & 98 & 24 & & 73/$-$70 & 59/$-$35 & & 44/$-$62 & 63/$-$16 & & 74/$-$69 & 24/$-$17 \\
0 & 71 & $-$7 & & 46/$-$38 & 0/9 & & 31/$-$19 & 8/13 & & 34/$-$31 & 8/22 \\
$+7\times10^{19}$ & 57 & $-$7 & & 25/$-$19 & 3/11 & & $-$8/3 & 17/19 & & 21/$-$16 & 4/25 \\
$+1.0\times10^{21}$ & 30 & 2 & & 20/$-$23 & $-$1/4 & & 0/13 & 3/9 & & 12/0 & 3/9 \\
\end{tabular}
\end{ruledtabular}
\end{table}

\begin{table}[h]
\caption{\label{tab:xzy}$\sigma^{x}_{zy}$ / $\sigma^{y}_{zx}$ (\shcu) against carrier density (negative: holes); in
O0 the two are equal and opposite. O2 rows as in Table~\ref{tab:shc} ($^\dagger$, $^\ddagger$).}
\begin{ruledtabular}
\begin{tabular}{lcccc}
carriers (cm$^{-3}$) & O0 & O1 & O2 & O3 \\
\hline
$-2.6\times10^{21}$ & $-217$ / 217 & $-193$ / 195 & $-181$ / 221 & $-239$ / 250 \\
$-1.0\times10^{21}$ & $-145$ / 145 & $-148$ / 126 & $-158$ / 91 & $-108$ / 100 \\
$-4.5\times10^{20}$ & $-95$ / 95 & $-99$ / 76 & $-127$ / 39 & $-60$ / 60 \\
$-7\times10^{19}$ & $-14$ / 14 & $-49$ / 22 & $-49$ / $-22$ & $-48$ / 39 \\
0 & 19 / $-19$ & 7 / $-31$ & 4 / $-47$ & 4 / $-19$ \\
$+7\times10^{19}$ & 23 / $-23$ & 3 / $-32$ & $-6$ / $-42$ & 7 / $-19$ \\
$+1.0\times10^{21}$ & 36 / $-36$ & 4 / $-41$ & $-5$ / $-51$ & 5 / $-19$ \\
\end{tabular}
\end{ruledtabular}
\end{table}

\section{Band and orbital origin of the SHC}\label{sec:origin}
To find where the hole-side increase comes from, we split the change $\Delta\sigma$ between mid-gap and a given hole
density by band and by orbital group, weighting the spin Berry curvature of each state by its weight on Eu~$d$,
Eu~$f$, Mn~$s$, Mn~$d$, Bi~$s$ and Bi~$p$ (Table~\ref{tab:origin}). The Fermi-sea total at a single $\mu$ is a sum
over all occupied states with large cancellations, so its split is not unique; the change is carried only by the
states between the two chemical potentials, and its split is. We use an unrefined $48\times48\times12$ mesh of the
relaxed Wannier models, which reproduces the refined hole-side values of Table~\ref{tab:shc} within $\approx15\%$.
In every order and for both components, $\geq98\%$ of $\Delta\sigma$ at $4.5\times10^{20}$~holes\,cm$^{-3}$ comes
from the top valence bands within $0.15|\mathbf{b}_1|$ of the $\Gamma$--A line; at $2.6\times10^{21}$~holes\,cm$^{-3}$
this share falls to 40--90\% as the hole pocket grows. The orbital character depends on the moment direction even
though the totals do not: in O0 the change in $\sigma^{z}_{xy}$ is 66\% Bi~$p$ and 22\% Mn~$d$, whereas with the
moments in the plane (O1, O3) Mn~$d$ (34--36\%) and Bi~$p$ (24--32\%) contribute comparably, with Eu~$f$ 10--14\%
and, in O1, Bi~$s$ 16\%. $\sigma^{x}_{yz}$ follows the same pattern. In O2 Mn~$d$ dominates both components; its
split of $\sigma^{z}_{xy}$ is not stable beyond $4.5\times10^{20}$~holes\,cm$^{-3}$, where groups cancel at the
$\pm50\%$ level. The hole-side SHC is therefore carried by the hybridized Bi~$p$--Mn~$d$ top valence band at the zone
centre, with Eu~$f$ weight entering when the moments lie in the plane.

\begin{table}[h]
\caption{\label{tab:origin}Origin of the change in SHC from mid-gap to $4.5\times10^{20}$~holes\,cm$^{-3}$:
$\Delta\sigma$ (\shcu, unrefined $48\times48\times12$ mesh), share from $|\mathbf{k}_\parallel|<0.15|\mathbf{b}_1|$
(``$\Gamma$--A'') and split by orbital group (\%).}
\begin{ruledtabular}
\begin{tabular}{llrrrrrrrr}
 & & $\Delta\sigma$ & $\Gamma$--A & Bi $p$ & Mn $d$ & Bi $s$ & Eu $f$ & Eu $d$ & Mn $s$ \\
\hline
$\sigma^{z}_{xy}$ & O0 & 88 & 100 & 66 & 22 & 4 & 4 & 4 & $-1$ \\
 & O1 & 97 & 99 & 24 & 36 & 16 & 10 & 9 & 6 \\
 & O2 & 47 & 104 & $-9$ & 72 & 6 & 10 & 9 & 13 \\
 & O3 & 80 & 100 & 32 & 34 & 4 & 14 & 10 & 5 \\
$\sigma^{x}_{yz}$ & O0 & 100 & 99 & 47 & 26 & 7 & 5 & 5 & 11 \\
 & O1 & 109 & 98 & 24 & 33 & 17 & 12 & 9 & 5 \\
 & O2 & 105 & 100 & 35 & 37 & 6 & 11 & 4 & 8 \\
 & O3 & 40 & 99 & 34 & 29 & 7 & 15 & 9 & 6 \\
\end{tabular}
\end{ruledtabular}
\end{table}

The split of the hole-side change of the SHC by orbital group (Table~\ref{tab:origin}) uses an unrefined
$48\times48\times12$ mesh. Table~\ref{tab:originconv} compares it with a $24\times24\times6$ mesh. The dominant groups
and the localization of the change near the $\Gamma$--A line ($\geq98\%$ on both meshes) are the same; the shares move
by up to $\sim15$ points for O0 and O1 and more for O2, whose $\sigma^{z}_{xy}$ split is not stable
(see above).

\begin{table}[h]
\caption{\label{tab:originconv}Change $\Delta\sigma$ of the SHC (\shcu) from the neutral point to
$4.5\times10^{20}$~holes\,cm$^{-3}$ and its two largest orbital shares (\%), on $24\times24\times6$ and
$48\times48\times12$ meshes (no refinement).}
\begin{ruledtabular}
\begin{tabular}{llcc}
Component & Order & $24\times24\times6$ & $48\times48\times12$ (Table~\ref{tab:origin}) \\
\hline
$\sigma^{z}_{xy}$ & O0 & 116: Bi $p$ 53, Mn $d$ 21 & 88: Bi $p$ 66, Mn $d$ 22 \\
 & O1 & 119: Mn $d$ 35, Bi $p$ 24 & 97: Mn $d$ 36, Bi $p$ 24 \\
 & O2 & 69: Mn $d$ 44, Bi $p$ 25 & 47: Mn $d$ 72, Mn $s$ 13 \\
 & O3 & 93: Mn $d$ 34, Bi $p$ 32 & 80: Mn $d$ 34, Bi $p$ 32 \\
$\sigma^{x}_{yz}$ & O0 & 107: Bi $p$ 62, Mn $d$ 30 & 100: Bi $p$ 47, Mn $d$ 26 \\
 & O1 & 114: Mn $d$ 34, Bi $p$ 26 & 109: Mn $d$ 33, Bi $p$ 24 \\
 & O2 & 125: Mn $d$ 58, Eu $f$ 19 & 105: Mn $d$ 37, Bi $p$ 35 \\
 & O3 & 31: Bi $p$ 37, Mn $d$ 27 & 40: Bi $p$ 34, Mn $d$ 29 \\
\end{tabular}
\end{ruledtabular}
\end{table}

\section{Origin of the O2 anomalous Hall conductivity}\label{sec:ahc}
In O0, O1 and O3, $\mathcal{PT}$ symmetry forbids the AHC; the computed values stay below 1--6~\Scm{} within
$\pm1$~eV, the numerical noise of the unsymmetrized DFT and Wannier data. Ferromagnetic Eu (O2) breaks $\mathcal{PT}$:
with the moments along $a$ only $\sigma_{yz}$ is allowed, and the computed $\sigma_{zx}$ and $\sigma_{xy}$ stay below
4.4~\Scm{} within $\pm1$~eV. $\sigma_{yz}$ is $-22$~\Scm{} at the neutral point (Fig.~4 of the main text; $-12$ to $-22$~\Scm{} with the degeneracy
threshold, Sec.~\ref{sec:symm}). Light hole doping
deepens it to $-62$~\Scm{} at $5\times10^{19}$~holes\,cm$^{-3}$; beyond, it returns to about $-20$~\Scm{} at
$4.5\times10^{20}$--$10^{21}$ and $-10$~\Scm{} at $2.6\times10^{21}$~holes\,cm$^{-3}$. On the electron side it
stays near $-11$~\Scm{} up to $10^{20}$~electrons\,cm$^{-3}$, changes sign at $1.7\times10^{20}$, and reaches
$+20$~\Scm{} at $10^{21}$~electrons\,cm$^{-3}$. The native implementation in PRAYOGA~\cite{PRAYOGApaper,PRAYOGAv100}
(Sec.~\ref{sec:native}), which uses only the derivatives of the Wannier Hamiltonian, gives the same curve (correlation 0.98, RMS difference 5~\Scm{} over $-0.95$ to $+0.55$~eV), so
the Berry-connection terms of the Wannier functions contribute little. A finite $\sigma_{yz}$ therefore identifies
ferromagnetic Eu stacking; its sign at a given doping tells hole from heavily electron-doped samples.

The Berry curvature behind $\sigma_{yz}$ sits in two places (native kernel, $48\times48\times12$ mesh with the region
$|\mathbf{k}_\parallel|<0.115|\mathbf{b}_1|$ around $\Gamma$--A refined fourfold in plane and twofold along $c$;
$\sigma_{yz}=-17$ and $-60$~\Scm{} at the neutral point and at $5\times10^{19}$~holes\,cm$^{-3}$; this kernel
leaves out the position-matrix terms and uses this fixed refinement instead of WannierBerri's adaptive one, hence
$-17$ rather than the $-22$~\Scm{} of the main text). At the neutral
point 81\% of $\sigma_{yz}$ comes from within $0.1|\mathbf{b}_1|$ of the $\Gamma$--A line, where the valence and
conduction bands approach each other. There the four uppermost valence pairs carry curvatures of up to
$\pm260$~\Scm{} each that nearly cancel: ferromagnetic Eu splits the pairs that $\mathcal{PT}$ keeps degenerate in
the other orders, and $\sigma_{yz}$ is the small remainder. Removing the first holes empties the top of this valence
band near $\Gamma$ ($|k_z|<\pi/4c$ carries 82\% of the change), which holds the negative curvature of the uppermost
pair alone; $\sigma_{yz}$ therefore drops by 44~\Scm{} to its extremum. This change is shared among Bi~$s$ (29\%),
Mn~$d$ (22\%), Bi~$p$ (20\%), Eu~$f$ (17\%) and Eu~$d$ (11\%), i.e.\ the hybridized Mn--Bi band carries Eu~$4f$
weight, through which the Eu exchange field enters. Deeper hole doping reaches pairs of opposite curvature, and
$\sigma_{yz}$ returns to about $-20$~\Scm. On the electron side the curvature of the lowest conduction pair at the
zone boundary decides the sign: from $10^{20}$ to $10^{21}$~electrons\,cm$^{-3}$ the electron pockets at M and L
($|\mathbf{k}_\parallel|>0.25|\mathbf{b}_1|$, 98\% of the change) add $+39$~\Scm, carried by Mn~$d$ (45\%), Eu~$f$
(26\%) and Eu~$d$ (13\%). The anomalous Hall response of O2 is thus not a Fermi-sea property of deep bands but of the
exchange-split band edges: its size and sign follow the doping, which a gate or Eu-site substitution can set.

Table~\ref{tab:ahcorigin} gives the split of $\sigma_{yz}$ of O2 behind the analysis above (native kernel,
$48\times48\times12$ mesh with the box $|k_{1,2}|<0.115$ around the $\Gamma$--A line refined fourfold in plane and
twofold along $c$; 72\,660 $k$ points). The band-resolved contributions of the four uppermost valence pairs are
large and of alternating sign ($-260$, $+256$, $-199$, $+107$~\Scm{} at the neutral point), and the Fermi-sea split by
orbital group is dominated by cancellations (Eu~$d$ $+267$, Bi~$p$ $-169$, Mn~$d$ $-118$~\Scm); only the changes
between chemical potentials are split by orbital above.

\begin{table}[h]
\caption{\label{tab:ahcorigin}$\sigma_{yz}$ of O2 (\Scm, native kernel) and its distribution in $k$: in-plane
distance from the $\Gamma$--A line in units of $|\mathbf{b}_1|$, and $|k_z|$ in units of $2\pi/c$.}
\begin{ruledtabular}
\begin{tabular}{lccccccc}
 & $\sigma_{yz}$ & $<0.10$ & 0.10--0.25 & 0.25--0.40 & $>0.40$ & $|k_z|<1/8$ & $|k_z|>3/8$ \\
\hline
neutral point ($+0.160$~eV) & $-16.9$ & $-13.7$ & $-0.1$ & $-1.0$ & $-2.2$ & $-1.9$ & $-2.7$ \\
$5\times10^{19}$ holes ($-0.030$~eV) & $-60.4$ & $-57.3$ & $-0.1$ & $-1.0$ & $-2.0$ & $-37.4$ & $-3.6$ \\
$4.5\times10^{20}$ holes ($-0.304$~eV) & $-27.8$ & $-13.5$ & $-11.2$ & $-1.0$ & $-2.0$ & $-4.8$ & $-8.2$ \\
$10^{21}$ holes ($-0.482$~eV) & $-16.5$ & $-0.6$ & $-12.9$ & $-1.0$ & $-2.0$ & $-0.1$ & $-8.6$ \\
$10^{20}$ electrons ($+0.236$~eV) & $-16.4$ & $-11.3$ & $-0.1$ & $-0.6$ & $-4.4$ & $-8.1$ & $-0.4$ \\
$10^{21}$ electrons ($+0.387$~eV) & $+21.9$ & $-12.9$ & $-0.1$ & $+7.0$ & $+27.8$ & $+5.3$ & $+8.3$ \\
\end{tabular}
\end{ruledtabular}
\end{table}

\section{Charge transport and spin Hall angles}\label{sec:transport}
The conductivity is anisotropic: for $4.5\times10^{20}$--$10^{21}$~holes\,cm$^{-3}$, $\sigma_{zz}/\sigma_{xx}=0.35$--0.5 for O0--O2 and 0.1--0.2 for O3.
At $4.5\times10^{20}$~holes\,cm$^{-3}$ and $\tau=10$~fs, $\sigma_{xx}=2800$--3300~\Scm{} in all orders, while
$\sigma_{zz}$ is 1080--1450~\Scm{} for O0--O2 and 356~\Scm{} for O3: G-type Mn stacking weakens the interlayer
hopping. Near neutrality the Seebeck coefficient is negative in plane in all orders ($S_{xx}\approx-140$ to $-250~\mu$V/K)
and, for O0 and O1, positive along $c$ ($S_{zz}\approx+35~\mu$V/K): electrons dominate in-plane and holes out-of-plane
transport.

At 300~K the chemical potential that balances thermally excited electrons and holes in the same density of states
lies at $+0.11$~eV, 50~meV below mid-gap, because the conduction-band density of states rises much faster above the
20-meV gap than the valence-band density of states falls below it; there $\sigma^{z}_{xy}/\sigma^{z}_{yx}$ = 53/$-46$
(O1) and 34/$-38$~\shcu{} (O2).

Table~\ref{tab:angle} gives the conductivities and spin Hall angles at two hole densities. The angles scale as
$1/\tau$, but the ratios between orders do not depend on $\tau$.

\begin{table}[h]
\caption{\label{tab:angle}Conductivity and spin Hall angles on the hole side ($\tau=10$~fs, 300~K): in-plane
($\sigma_{xx}$) and out-of-plane ($\sigma_{zz}$) conductivity and the angles $\theta^{z}_{xy}$ / $\theta^{x}_{yz}$ (\%). The angles scale as $1/\tau$.}
\begin{ruledtabular}
\begin{tabular}{lccc}
Order & carriers (cm$^{-3}$) & $\sigma_{xx}$ / $\sigma_{zz}$ (\Scm) & $\theta^{z}_{xy}$ / $\theta^{x}_{yz}$ \\
\hline
O0 & $-4.5\times10^{20}$ & 3060 / 1080 & 10.5 / 18.4 \\
   & $-1.0\times10^{21}$ & 5000 / 2190 & 8.1 / 11.2 \\
O1 & $-4.5\times10^{20}$ & 2800 / 1200 & 11.2 / 18.9 \\
   & $-1.0\times10^{21}$ & 4770 / 2230 & 8.9 / 15.2 \\
O2 & $-4.5\times10^{20}$ & 2834 / 1446 & 6.4 / 15.4 \\
   & $-1.0\times10^{21}$ & 4865 / 2532 & 5.9 / 14.3 \\
O3 & $-4.5\times10^{20}$ & 3300 / 356 & 7.0 / 28.1 \\
   & $-1.0\times10^{21}$ & 4859 / 824 & 5.2 / 27.6 \\
\end{tabular}
\end{ruledtabular}
\end{table}

\section{Degeneracy threshold for O2}\label{sec:degen}
\begin{figure}[h]
\includegraphics[width=0.85\textwidth]{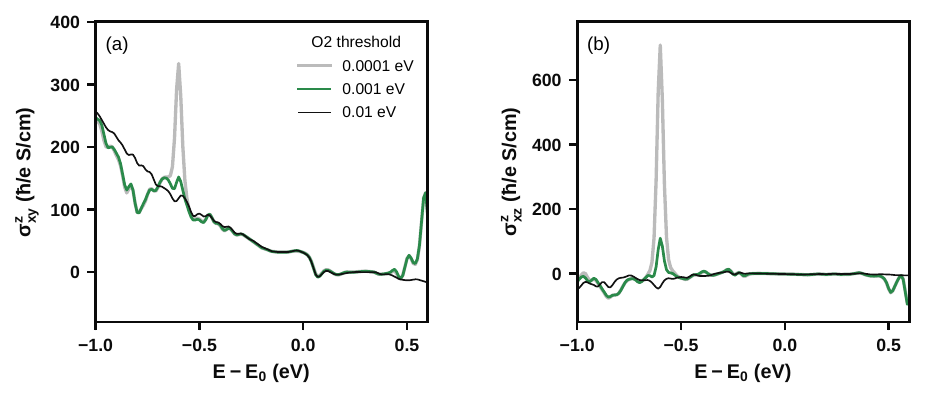}
\caption{\label{fig:degen}SHC of O2 for degeneracy thresholds of $10^{-4}$ (grey), $10^{-3}$ (green, used) and
$10^{-2}$~eV (black): (a) $\sigma^{z}_{xy}$, (b) $\sigma^{z}_{xz}$, against energy relative to the neutral point
($48\times48\times12$ mesh with adaptive refinement, batches of $8\times8\times3$). The feature at $-0.44$~eV relative
to $E_F$ ($-0.60$~eV here) depends on the threshold and breaks the symmetry of O2: it is a threshold artefact of the
base mesh.}
\end{figure}

In the $\mathcal{PT}$-symmetric orders every band is a degenerate pair, split in the Wannier models by a few meV;
pairs closer than 0.01~eV are excluded from the interband sum. O2 has no such pairs, and its bands approach each other
only at avoided crossings. With a threshold of $10^{-4}$~eV every component shows a 0.04-eV-wide spike at
$E-E_F=-0.44$~eV ($\sigma^{z}_{xz}=708$, $\sigma^{x}_{zz}=450$, $\sigma^{z}_{xy}=333$~\shcu), which $10^{-3}$~eV
reduces (110, 94 and 152~\shcu) and $10^{-2}$~eV removes ($-41$, $-1$ and 118~\shcu) (Fig.~\ref{fig:degen}). The
feature breaks the symmetry of O2 (the forbidden $\sigma^{z}_{zz}$ is 454, 169 and 13~\shcu{} there for the three
thresholds), so it is an artefact of the base mesh and the threshold; it appears without refinement too. Near the
neutral point $10^{-4}$ and $10^{-3}$~eV agree within 6~\shcu, and on the hole side away from $-0.44$~eV within
6~\shcu{} at $4.5\times10^{20}$~holes\,cm$^{-3}$. There $10^{-2}$~eV changes the in-plane-spin components by
20--50\% ($\sigma^{x}_{yz}$ 111 $\to$ 134, $\sigma^{y}_{xz}$ $-112\to-78$, $\sigma^{y}_{zx}$ 39 $\to$ 59~\shcu), by the
same amount without refinement: the larger threshold drops genuine interband terms. We use $10^{-3}$~eV for O2; the
$10^{21}$~holes\,cm$^{-3}$ row, 42~meV from the feature, depends on the threshold (Table~\ref{tab:shc}).

\section{Symmetrization in WannierBerri}\label{sec:symm}
WannierBerri can symmetrize the real-space matrices of a Wannier model with the magnetic group of the crystal before
the $k$-space sums. For the spin Hall conductivity of these magnetic orders this symmetrization of the spin-current
matrices of Ref.~\cite{Qiao2018} does not preserve the tensor: for O0, the symmetrized $\sigma^{z}_{xy}(E)$ is
anticorrelated with the unsymmetrized one (correlation $-0.3$ within $\pm1$~eV), and for O2 components reach
$\sim2500$~\shcu. The symmetry group passed to WannierBerri (the magnetic point group $\bar 3'm$ of O0 with the moments
along $c$, 12 operations of which 6 combine with time reversal) and the projections are correct. Without
symmetrization the WannierBerri tensors agree with an independent implementation (Sec.~\ref{sec:native}).

\begin{figure}[h]
\includegraphics[width=0.85\textwidth]{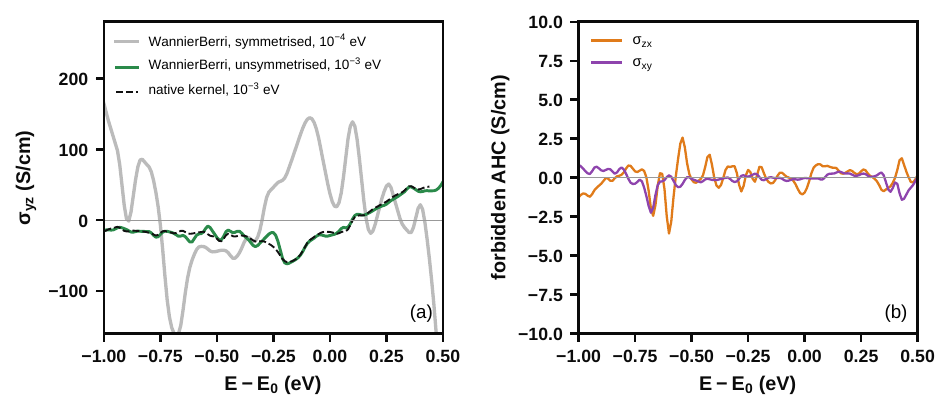}
\caption{\label{fig:ahcchk}AHC of O2. (a) $\sigma_{yz}$ from WannierBerri with symmetrization (grey, threshold
$10^{-4}$~eV; discarded), without symmetrization (green, $10^{-3}$~eV; used in the main text) and from the native
implementation (dashed). (b) The components forbidden by the O2 symmetry in the unsymmetrized WannierBerri run.}
\end{figure}

The anomalous Hall conductivity of O2 behaves the same way (Fig.~\ref{fig:ahcchk}). The symmetrized run
(degeneracy threshold $10^{-4}$~eV) gives $\sigma_{yz}=+38$~\Scm{} at the neutral point and a curve uncorrelated with
the unsymmetrized one (correlation $-0.12$ from $-0.95$ to $+0.55$~eV). The unsymmetrized WannierBerri result
($10^{-3}$~eV), which includes the Berry connection of the Wannier functions, and the native implementation, which
uses only the derivatives of the Wannier Hamiltonian, agree with correlation 0.98 and an RMS difference of 5~\Scm{},
and the components forbidden by symmetry, $\sigma_{zx}$ and $\sigma_{xy}$, stay below 3.6~\Scm{} there. Unlike the
SHC, the unsymmetrized AHC does not depend on the degeneracy threshold: runs with $10^{-4}$ and $10^{-2}$~eV
on a second computer agree with the result used here ($10^{-3}$~eV) with correlations of 0.993 and 0.963 and RMS
differences of 2.7 and 6.1~\Scm{} (from $-0.95$ to $+0.55$~eV), with no spike; only the small in-gap value at the
neutral point varies, between $-12$ and $-22$~\Scm. All spin and
anomalous Hall results of the main text are therefore unsymmetrized; the symmetry-forbidden components measure the
numerical noise (Table~\ref{tab:orders}).

\section{WannierBerri against an independent implementation}\label{sec:native}
\begin{figure}[h]
\includegraphics[width=0.85\textwidth]{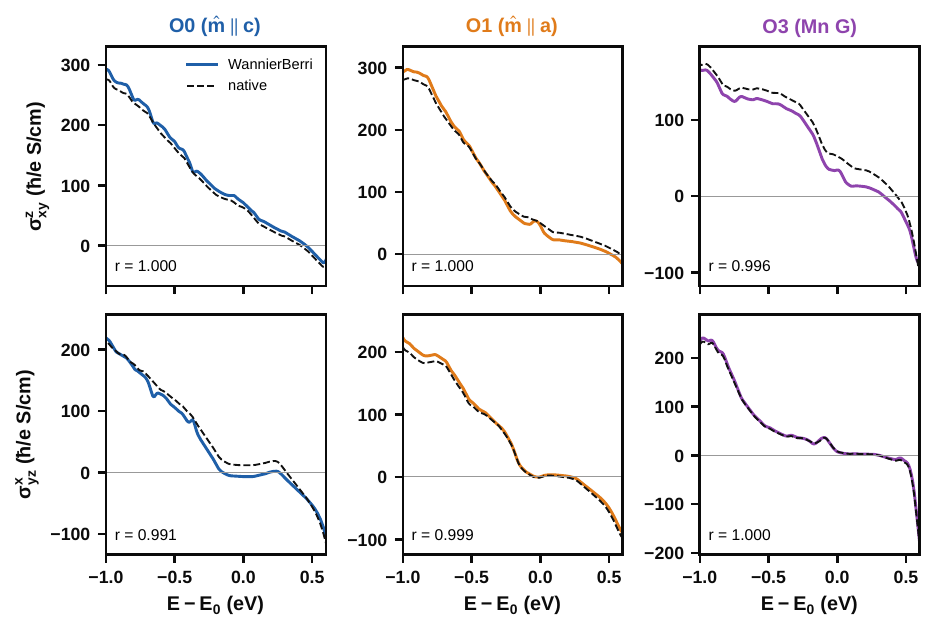}
\caption{\label{fig:native}$\sigma^{z}_{xy}$ (top) and $\sigma^{x}_{yz}$ (bottom) of O0, O1 and O3 from WannierBerri
(unsymmetrized, solid) and from the native implementation in PRAYOGA~\cite{PRAYOGApaper,PRAYOGAv100} (dashed), with their correlation $r$ within $\pm1$~eV of
$E_F$.}
\end{figure}

As an independent check of WannierBerri~\cite{Tsirkin2021}, we used the native implementation of the Kubo formula
and of Boltzmann transport in PRAYOGA~\cite{PRAYOGApaper,PRAYOGAv100}, an open web platform for quantum-materials
simulation that we develop; its Wannier-based modules start from the same Wannier90 tight-binding models and are
written independently of WannierBerri. It evaluates Eq.~(1) of the main text with the spin operator taken from the Wannier spin
matrices and the velocity from the derivatives of the Wannier Hamiltonian (no Berry-connection terms), on the same
$48\times48\times12$ mesh with adaptive refinement of the cells within 0.5~eV of the scanned Fermi energies and the
same degeneracy thresholds. For O0, O1 and O3 it reproduces the WannierBerri $\sigma^{z}_{xy}$ and $\sigma^{x}_{yz}$
with correlations of 0.991--1.000 within $\pm1$~eV (Fig.~\ref{fig:native}); over all components that exceed
50~\shcu{} there the correlations are 0.94--1.00. The two differ most near the neutral point, where the position-matrix and spin-current
terms that only WannierBerri includes change the small in-gap values by 10--25\% (O0 $\sigma^{z}_{xy}$: 63 against
71~\shcu); on the hole side they agree within 5--10\%. For the charge transport, the Boltzmann implementation of PRAYOGA
and BoltzWann~\cite{Pizzi2014} give the same conductivity of O0 (ratio 1.000) and Seebeck coefficients within 0.1--0.7~$\mu$V/K.

\end{document}